\documentclass[aps,prl,twocolumn,10pt,floatfix,footinbib,groupedaddress,longbibliography]{revtex4-2}
\usepackage{times}
\usepackage{graphicx,array,tabularx,bm,amsmath,amssymb,multirow}
\usepackage[colorlinks=true,pdfstartview={FitV null},linkcolor=blue,citecolor=blue,urlcolor=blue]{hyperref}
\newcommand{\PT}{\mathcal P\mathcal T}
\newcommand{\cri}{CrI$_3$}
\begin{document}

\title{Chiral Bulk Spin Photovoltaic Effect in Canted Antiferromagnets}

\author{Xinyue Liu,$^{1}$ Fuming Xu,$^{2,4}$ Lei Zhang,$^{1,5,*}$ and Jun Chen$^{3,5,\dagger}$}
\affiliation{$^1$State Key Laboratory of Quantum Optics Technologies and Devices, Institute of Laser Spectroscopy, Shanxi University, Taiyuan 030006, China\\
	$^2$College of Physics and Optoelectronic Engineering, Shenzhen University, Shenzhen 518060, China\\
	$^3$State Key Laboratory of Quantum Optics Technologies and Devices, Institute of Theoretical Physics, Shanxi University, Taiyuan 030006, China\\
	$^4$Quantum Science Center of Guangdong-Hongkong-Macao Greater Bay Area (Guangdong), Shenzhen 518045, China\\
	$^5$Collaborative Innovation Center of Extreme Optics, Shanxi University, Taiyuan 030006, China}
\begin{abstract}
We classify resonant interband spin shift and injection currents by their inversion ($\mathcal P$) and time-reversal ($\mathcal T$) properties. In antiferromagnets with centrosymmetric parent lattices and inversion-related sublattices, symmetric canting can break the $\PT$ symmetry of the collinear state. This permits two time-even responses of magnetic origin, namely chiral spin injection under linear polarization and helicity-odd chiral spin shift under circular polarization. Within one N\'eel domain, $\PT$ relates states of opposite vector spin chirality, reversing both chiral currents while preserving the time-odd magnetic background. First-principles calculations for monoclinic bilayer CrI$_3$ confirm this intradomain reversal. The chiral currents also reverse between domains at fixed net magnetization, so the net moment alone cannot determine their sign. Under linearly polarized light, $\PT$-related transitions at the same crystal momentum have equal optical weights but induce opposite changes in spin current. At fixed light polarization and flow direction, rotating the canting plane can confine chiral injection and magnetic shift to orthogonal spin polarizations. This symmetry-enforced separation is independent of the scalar relaxation time. These results suggest an optical probe of vector spin chirality and a means of selecting the transported spin polarization.
\end{abstract}
\maketitle
\raggedbottom

\emph{Introduction}---Zero-bias photocurrents offer a sensitive probe of crystalline symmetry and carrier transport in quantum materials~\cite{maProbe,zhang,dong}.
Beyond charge currents, photoexcited carriers with opposite spins can drive a dc spin flow~\cite{spinbh,stevens,werake,oneph,chenSiC,taoPGE,zhangRibbon,yangGermanene} through the bulk spin photovoltaic effect~\cite{yangspin,mu}, providing a contactless route to ultrafast spin-current generation~\cite{injexp,zhaoBallistic,xiaoPerspective}.
In antiferromagnets, magnetic order controls this transport even at zero net magnetization~\cite{jungAF,xiaoPerspective} by breaking the inversion symmetry ($\mathcal P$) of the parent lattice~\cite{afshg,zhang,wangq}.
In particular, when collinear antiferromagnetic order breaks inversion while preserving combined spatial inversion and time reversal ($\PT$), resonant interband transitions drive a linear-polarization spin shift current~\cite{youngspin13,xiao} and a helicity-odd circular spin injection current~\cite{fei}, both of which are time-odd and reverse sign when all moments are flipped~\cite{lihm}. More broadly, studies of layered antiferromagnets and altermagnets have shown how the N\'eel vector orientation~\cite{mnpsliu,pei}, magnetic sublattices~\cite{neel}, and spin-group symmetries~\cite{sivspin,altspin,yangSliding} dictate the flow direction and spin polarization of photocurrents. In noncollinear magnets, however, neighboring moments preserve their relative handedness under global spin reversal~\cite{chiralhall,shg}, enabling magnetically driven spin photocurrents that are even under $\mathcal T$~\cite{merte,cuono26}.
\begin{figure}[t]
	\centering
	\includegraphics[width=\columnwidth]{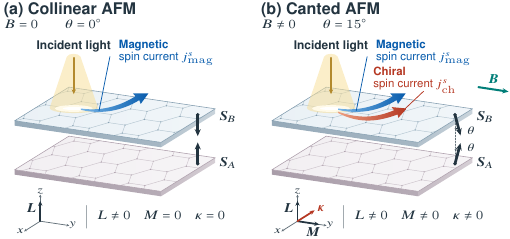}
	\caption{Spin photocurrents in a bilayer antiferromagnet (AFM).
		(a) In the collinear state ($\mathbf B = 0$, $\theta = 0^\circ$), antiparallel layer moments $\mathbf S_A$ and $\mathbf S_B$ produce $\mathbf L \neq 0$ and $\mathbf M = \bm\kappa = 0$. With $\PT$ symmetry preserved, only the time-odd magnetic spin current $j_{\rm mag}^s$ flows (blue arrow), with spin polarization $s$.
		(b) A transverse field $\mathbf B \perp \mathbf L$ cants $\mathbf S_A$ and $\mathbf S_B$ by an angle $\theta$ (shown for $\theta = 15^\circ$), generating $\mathbf M$ and vector spin chirality $\bm\kappa = 2\mathbf L \times \mathbf M$. This chirality breaks $\PT$ symmetry and activates the time-even chiral spin current $j_{\rm ch}^s$ (red arrow).}
	\label{f:domains}
\end{figure}

A minimal realization arises in a two-sublattice antiferromagnet with unit moments $\mathbf S_A$ and $\mathbf S_B$, defining the N\'eel vector \mbox{$\mathbf L=(\mathbf S_A-\mathbf S_B)/2$} and normalized net moment \mbox{$\mathbf M=(\mathbf S_A+\mathbf S_B)/2$}.
We consider symmetric canting toward a transverse field at fixed N\'eel orientation~\cite{songfield,shg}. This canting breaks $\PT$ and generates the time-even vector spin chirality $\bm\kappa=\mathbf S_A\times\mathbf S_B=2\mathbf L\times\mathbf M$ [Fig.~\ref{f:domains}].
Global spin reversal flips both $\mathbf L$ and $\mathbf M$ while preserving $\bm\kappa$, whereas spatial inversion reverses $\bm\kappa$ whenever it exchanges the two sublattices; thus even a centrosymmetric lattice can host an inversion-odd, time-even magnetic order parameter.
Vector spin chirality drives spin-induced ferroelectricity~\cite{katsura,kenzel,mostovoy,yamasaki}, the chiral Hall effect~\cite{chiralhall}, and time-even second-order optical responses such as chiral second-harmonic generation~\cite{shg} and the chiral bulk charge photovoltaic effect~\cite{wu} in bilayer CrSBr.
Extending this chiral mechanism from charge to spin, however, introduces two qualitative changes.
First, because charge is a time-even scalar whereas spin is a time-odd axial vector~\cite{lihm,birss}, the optical selection rules for time-even resonant interband responses invert: linear polarization selects charge shift and spin injection, whereas helicity-odd circular polarization selects charge injection and spin shift~\cite{sipe,yangspin,lihm}.
Second, spin currents carry a polarization index distinct from their flow direction~\cite{sivspin,altspin}.
Although canting-induced chiral spin photocurrents were recently predicted in Mn$_2$Au~\cite{merte}, their microscopic origin and a general symmetry framework isolating them from collinear and ferromagnetic backgrounds remain to be established.
Can the handedness and plane of spin canting provide distinct controls over the sign and spin polarization of bulk spin photocurrents?

In this Letter, we answer this question by developing a symmetry-based theory of the chiral bulk spin photovoltaic effect in canted antiferromagnets.
Distinguishing $\mathcal P$ and $\mathcal T$ parities defines two time-even magnetic channels: linear chiral spin injection (CSIC) and helicity-odd circular chiral spin shift (CSSC).
The same $\PT$ symmetry that forbids both channels in the collinear state pairs opposite-chirality canted states within a single N\'eel domain, reversing only the chiral currents across the spectrum.
First-principles calculations for three canted states of monoclinic bilayer \cri{} confirm chiral current reversal at fixed $\mathbf L$ and, separately, at fixed $\mathbf M$. For linearly polarized light, $\PT$-related transitions at the same crystal momentum have equal energies and optical weights but induce opposite changes in spin current, reversing the injection peak.
Rotating the canting plane further switches CSIC from longitudinal to transverse spin polarization, separating it by symmetry from the longitudinal magnetic shift background.

\par\clubpenalty=10000\relax
\emph{Theoretical formalism}---In the electric-dipole approximation, a uniform monochromatic field $\mathbf E e^{-i\omega t}+\mathrm{c.c.}$ drives resonant interband spin shift and injection currents. Within the constant relaxation-time approximation (relaxation time $\tau$), their steady-state contribution to the bulk spin photocurrent is~\cite{sipe,yangspin,lihm,aversa}
\begin{equation}
	j_a^s=2\sum_{bc}\big[\sigma^{s;abc}(\omega)+\tau\eta^{s;abc}(\omega)\big]E_bE_c^* ,
	\label{eq:response}
\end{equation}
where $a$ labels the flow direction, $s$ the spin polarization, and $b,c$ the field components at $+\omega$ and $-\omega$, respectively, with the factor of two accounting for both frequency orderings. Adopting the conventional spin-current operator $\hat J_a^s=\{\hat v_a,\hat s_s\}/2$ with $\hat s_s=\hbar\hat\sigma_s/2$~\cite{spinshi,qiaospin}, the independent-particle spin shift conductivity $\sigma$ and spin injection rate $\eta$ read~\cite{lihm,nlqg}
\begin{equation}
	\begin{aligned}
		\sigma^{s;abc}(\omega)
		&=\frac{i\pi e^2}{2\hbar^2\omega^2}
		\sum_{n\ne m}\int_{\mathrm{BZ}}\!\frac{d^3k}{(2\pi)^3}\,
		f_{nm}\,\delta(\omega-\omega_{mn})\\[-1pt]
		&\quad\times\bigl(d_{mn}^{s,b;a}v_{nm}^{c}
		-d_{nm}^{s,c;a}v_{mn}^{b}\bigr),\\
		\eta^{s;abc}(\omega)
		&=\frac{\pi e^2}{\hbar^2}
		\sum_{n\ne m}\int_{\mathrm{BZ}}\!\frac{d^3k}{(2\pi)^3}\,
		f_{nm}\,\delta(\omega-\omega_{mn})\\[-1pt]
		&\quad\times\bigl(J_{mm}^{s,a}-J_{nn}^{s,a}\bigr)
		r_{mn}^{b}r_{nm}^{c}.
	\end{aligned}
	\label{eq:sh}
\end{equation}
Here $e$ is the elementary charge, $f_{nm}=f_n-f_m$ is the occupation difference, and $\hbar\omega_{mn}=\epsilon_m-\epsilon_n$ is the transition energy for absorption $n\to m$, while $r$, $v$, and $J$ denote position, velocity, and spin-current matrix elements, respectively. Physically, $\eta$ weights the photoexcited change in intraband spin current $J_{mm}^{s,a}-J_{nn}^{s,a}$ by the transition weight $r_{mn}^{b}r_{nm}^{c}$, whereas $\sigma$ also samples virtual intermediate states through the generalized spin-velocity derivative $d$ [Eq.~(S4) of the Supplemental Material]~\cite{lihm,sm}.

\begin{table}[!ht]
	\caption{Resonant interband spin currents (shift / injection) by time-reversal parity and origin of inversion breaking. The two columns distinguish structural inversion breaking in nonmagnetic crystals from magnetic inversion breaking in centrosymmetric parent lattices. The magnetic $i$-type entry lists only chirality-odd terms.}
	\label{tab:channels}
	\begin{ruledtabular}
		\begin{tabular}{@{}lcc@{}}
			Time reversal parity & Crystal structure & Magnetic order\\
			\hline
			$i$ (even) & NSSC / NSIC & CSSC / CSIC\\
			$c$ (odd)  & --- & MSSC / MSIC\\
		\end{tabular}
	\end{ruledtabular}
\end{table}

Reality of $j_a^s$ requires Hermiticity in the optical indices, $(X^{s;abc})^*=X^{s;acb}$ for $X=\sigma,\eta$. The real symmetric part couples to linear polarization and the imaginary antisymmetric part to optical helicity. Under $\mathcal T$, velocity and spin both reverse, leaving $\hat J_a^s$ invariant. Reversing all moments maps the injection integrand at $\mathbf k$ in Eq.~(\ref{eq:sh}) to its complex conjugate at $-\mathbf k$. The explicit $i$ in $\sigma$ gives an additional minus sign, so $\eta\mapsto\eta^*$ and $\sigma\mapsto-\sigma^*$~\cite{lihm}. Decomposing $X$ into time-even ($i$-type) and time-odd ($c$-type) parts, we find that $\eta_{(i)}$ and $\sigma_{(c)}$ are real and symmetric, whereas $\sigma_{(i)}$ and $\eta_{(c)}$ are imaginary and antisymmetric~\cite{youngspin13,fei,lihm}. For $E_y=ihE_x$ ($h=\pm1$), Eq.~(S6) of the Supplemental Material~\cite{sm} gives the plotted helicity-odd coefficients as $\mathrm{Im}(X^{s;axy}-X^{s;ayx})/2$, with $X=\sigma$ for CSSC and $X=\eta$ for MSIC.

Furthermore, under $\mathcal P$, $\hat v_a$ reverses while $\hat s_s$ is unchanged, so $\hat J_a^s$ changes sign whereas $E_bE_c^*$ is invariant. Both $i$- and $c$-type tensors are therefore $\mathcal P$-odd, making $i$-type coefficients $\PT$-odd and $c$-type coefficients $\PT$-even. Accordingly, noncentrosymmetric nonmagnetic crystals host $i$-type normal spin shift (NSSC) and injection (NSIC) currents~\cite{yangspin,lihm}, whereas $\PT$-symmetric collinear antiferromagnets forbid $i$-type responses and permit only $c$-type magnetic spin shift (MSSC) and injection (MSIC) currents~\cite{youngspin13,fei,lihm} (Table~\ref{tab:channels}).

In a centrosymmetric parent lattice with inversion-related magnetic sublattices, $\mathcal P$ reverses $\mathbf L$ at fixed $\mathbf M$, whereas $\PT$ reverses $\mathbf M$ at fixed $\mathbf L$. Consequently, every $\mathcal P$-odd tensor must be odd in $\mathbf L$ at fixed $\mathbf M$ and thus vanishes in the collinear ferromagnetic limit ($\mathbf L=0$). In addition, $\PT$ symmetry requires $i$-type coefficients to be odd in $\mathbf M$ at fixed $\mathbf L$ (and hence odd in both $\mathbf L$ and $\mathbf M$, matching the parity of $\bm\kappa=2\mathbf L\times\mathbf M$~\cite{shg,wu,merte}), whereas $c$-type coefficients are even in $\mathbf M$ at fixed $\mathbf L$. Along the symmetric canting path, we define the chiral magnetic $i$-type responses, i.e., CSSC and CSIC, by their odd parity under reversal of $\bm\kappa$. Note that this symmetry criterion does not imply a universal functional dependence of their amplitude on $|\bm\kappa|$.

As summarized in Table~\ref{tab:channels}, CSSC and NSSC share the shift tensor $\sigma_{(i)}^{s;abc}$, while CSIC and NSIC share the injection tensor $\eta_{(i)}^{s;abc}$; likewise, MSSC and MSIC enter $\sigma_{(c)}^{s;abc}$ and $\eta_{(c)}^{s;abc}$, respectively. Chiral spin photocurrents thus share the microscopic expressions and optical selection rules of normal spin photocurrents.

\begin{figure}[t]
	\centering
	\includegraphics[width=0.985\columnwidth]{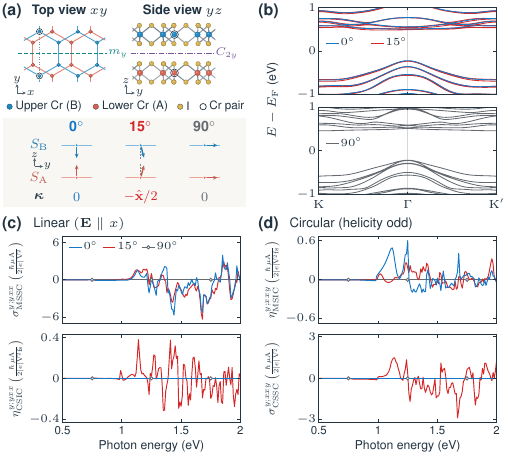}
	\caption{Spin photocurrents in monoclinic bilayer \cri{} for canting toward $+y$. (a) Crystal structure, layer moments, and vector spin chirality; rings mark symmetry-related Cr sites. (b) Electronic band structures relative to Fermi level for $\theta=0^\circ$ (blue), $15^\circ$ (red), and $90^\circ$ (gray). (c) Linear-polarization magnetic spin shift (top) and chiral spin injection (bottom) with spin polarization $s=y$ flowing along $y$ for $\mathbf E\parallel x$. (d) Helicity-odd circular magnetic spin injection (top) and chiral spin shift (bottom) with $s=y$ flowing along $x$.}
	\label{f:ends}
\end{figure}

\emph{Chiral spin photocurrents in bilayer \cri{}}---Monoclinic bilayer \cri{} provides a well-suited experimental platform for realizing this effect. A prototypical van der Waals magnet~\cite{huang}, it hosts interlayer antiferromagnetic order~\cite{sivmag,jiangstack,uig} on a centrosymmetric $C_{2h}$ lattice whose inversion exchanges the two layers [Fig.~\ref{f:ends}(a)]. Experiments have already established magnetic inversion breaking via second-harmonic generation~\cite{afshg}, magnetization- and helicity-sensitive photocurrents~\cite{songpv}, and continuous spin canting under an in-plane field up to saturation near $4$~T~\cite{songfield}, allowing vector spin chirality to emerge and vanish at fixed stacking.

We consider the zero-field N\'eel domain with lower- and upper-layer moments $\mathbf S_A \parallel +z$ and $\mathbf S_B \parallel -z$, respectively. Here $\bm\kappa=0$ and $\PT$ symmetry is preserved (magnetic point group $2/m'$)~\cite{zhang,liu}, allowing only the $c$-type MSSC and MSIC channels~\cite{youngspin13,fei,lihm}. Applying a field along $+y$ tilts both moments by an angle $\theta$ toward the field, yielding $L_z=\cos\theta$, $M_y=\sin\theta$, and $\kappa_x=-2L_zM_y=-\sin 2\theta$. For $0<|\theta|<90^\circ$, $\PT$ preserves $L_z$ while reversing $M_y$ and $\kappa_x$. It thus maps the $+\theta$ state to the distinct $-\theta$ state. Canting lowers the magnetic point group to $2$ and permits CSIC and CSSC (Tables~\ref{tab:channels} and~\ref{tab:selection}).

In this canted regime, the sole remaining nontrivial point symmetry is the twofold rotation $C_{2y}$ (Table~\ref{tab:selection} in the End Matter). For spin polarization along $y$, $C_{2y}$ preserves the spin-current component $j_y^y$ but reverses $j_x^y$. Because the linear-polarization drive $|E_x|^2$ is even under $C_{2y}$ whereas the helicity-odd circular drive $\mathrm{Im}(E_xE_y^*)$ is odd, linear and circular excitations selectively drive $y$-polarized spin flow along $y$ and $x$, respectively.

First-principles calculations at $\theta=15^\circ$ ($\kappa_x=-1/2$) show that canting lifts the $\PT$-protected twofold band degeneracy of the zero-field state [Fig.~\ref{f:ends}(b)]. Under $x$-polarized light, MSSC contributes to $j_y^y$ already at zero field, whereas canting activates a CSIC in the same component [Fig.~\ref{f:ends}(c)]. Under circularly polarized light, CSSC emerges alongside the helicity-odd MSIC in $j_x^y$ [Fig.~\ref{f:ends}(d)]. At saturation ($|\theta|=90^\circ$), the moments align with the field and $\bm\kappa$ vanishes even as the net moment reaches its maximum. Different symmetries suppress the chiral currents in the two collinear limits. At zero field, $\PT$ forbids only the $i$-type channels. At saturation, the parallel alignment restores inversion (magnetic point group $2/m$). Inversion reverses the spin current but preserves the quadratic optical drive, so all four bulk spin photocurrents vanish.

\begin{figure*}[t]
	\centering
	\includegraphics[width=\textwidth]{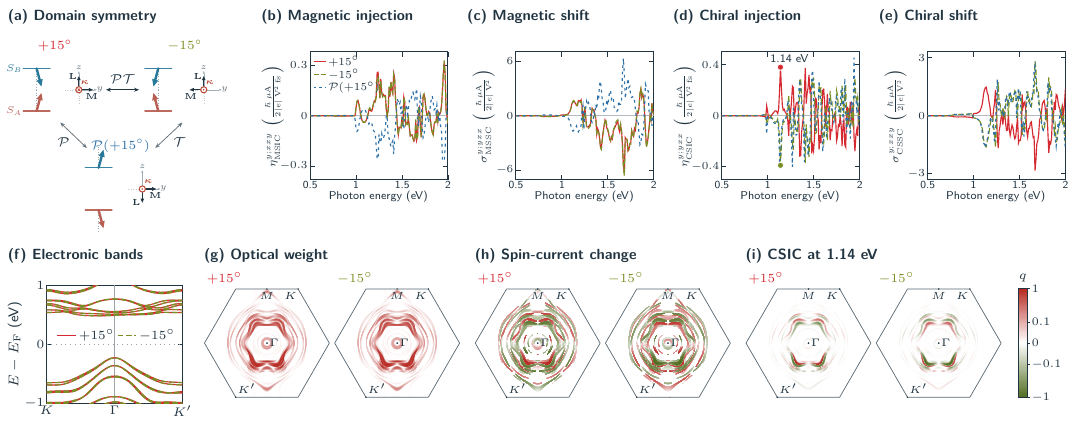}
	\caption{Symmetry-enforced reversal of chiral spin photocurrents in bilayer \cri{}. (a) Three canted magnetic configurations at $|\theta|=15^\circ$, with $\bm\kappa$ pointing into ($\otimes$) or out of ($\odot$) the $yz$ plane. (b,c) Magnetic spin injection and shift spectra and (d,e) chiral spin injection and shift spectra calculated independently for the $+15^\circ$ state (solid red), its $\PT$-partner $-15^\circ$ state (dashed olive), and its spatial-inversion ($\mathcal P$) partner (dotted blue). (f) Band structures for the $\pm 15^\circ$ states relative to their respective Fermi levels. (g)--(i) Momentum-resolved maps at $1.14$~eV showing the optical weight $W$, the optically weighted mean spin-current change per excitation, and the signed contribution to $\eta_{\rm CSIC}^{y;yxx}$, respectively, with (h) restricted to $W\geq 0.01W_{\max}$. Each panel plots $q$, the quantity normalized to its largest absolute value across both $\pm 15^\circ$ states~\cite{sm}.}
	\label{f:maps}
\end{figure*}
\flushbottom
\emph{Reversal of the chiral spin photocurrent}---In the canted state, oppositely directed fields cant the layer moments by $+15^\circ$ and $-15^\circ$, leaving the staggered moment $L_z$ invariant while reversing both the net moment $M_y$ and the vector spin chirality $\kappa_x$ [Fig.~\ref{f:maps}(a)]. Because these two configurations are related by $\PT$, they exhibit identical band dispersions throughout the Brillouin zone [Fig.~\ref{f:maps}(f)].

Despite having identical energy spectra, the two $\PT$-related states support distinct spin transport. Upon field reversal, the independently calculated MSSC ($x$-polarized) and MSIC (helicity-odd circular) spectra coincide closely, whereas the corresponding CSIC and CSSC spectra reverse sign [Fig.~\ref{f:maps}(b)--(e)]. This contrast follows directly from symmetry: all four response coefficients are $\mathcal P$-odd, but the $c$-type magnetic channels are $\mathcal T$-odd and therefore $\PT$-even, whereas the $i$-type chiral channels are $\mathcal T$-even and therefore $\PT$-odd. Consequently, at fixed light polarization, flow direction, and spin polarization, the half-difference of the photocurrents at opposite canting angles isolates the chiral contribution, while their half-sum extracts the time-odd magnetic background.

Could the net moment alone account for this reversal? To test this possibility, we exchange the layers by spatial inversion $\mathcal P$. Relative to the $+15^\circ$ state, the resulting configuration has the same $M_y$ but opposite $L_z$ and $\kappa_x$ [Fig.~\ref{f:maps}(a)]. All four calculated coefficients reverse sign between these two states at fixed $M_y$, as clearly seen at the $1.14$~eV resonance [Fig.~\ref{f:maps}(b)--(e)]. Conversely, global spin reversal maps this third configuration onto the $-15^\circ$ state. Across this $\mathcal T$-related pair, the two chiral coefficients retain their signs while the two magnetic coefficients reverse, matching their respective time-reversal parities. This three-state comparison under $\mathcal P$, $\mathcal T$, and $\PT$ shows that both chiral responses reverse with $\bm\kappa$ even at fixed net magnetization.

Why does the injection current change sign if the bands coincide? For $x$-polarized light, each resonant transition contributes to $\eta_{\rm CSIC}^{y;yxx}$ through the product of its optical weight $|r^x_{mn}|^2$ and its intraband spin-current change $J_{mm}^{y,y}-J_{nn}^{y,y}$. Between the two $\PT$-related canted states, partner transitions at the same $\mathbf k$ share identical energies and optical weights. However, because $\PT$ preserves velocity while reversing spin, the spin-current change $J_{mm}^{y,y}-J_{nn}^{y,y}$ reverses sign (extending to subspace traces at band degeneracies~\cite{sm}). In the independent calculations for $\pm 15^\circ$, the optical weight concentrates along essentially identical resonant contours around $\Gamma$ [Fig.~\ref{f:maps}(g)]. Along the optically brightest segments of these contours, the optically weighted mean spin-current change per excitation flips sign [Fig.~\ref{f:maps}(h)], causing the exact same regions of momentum space to deliver opposite contributions to the injection peak [Fig.~\ref{f:maps}(i)]. Having established how canting handedness reverses the spin photocurrent at fixed spin polarization, we next show how rotating the canting plane selects the transported spin polarization.

\begin{figure}[t]
	\centering
	\includegraphics[width=\columnwidth]{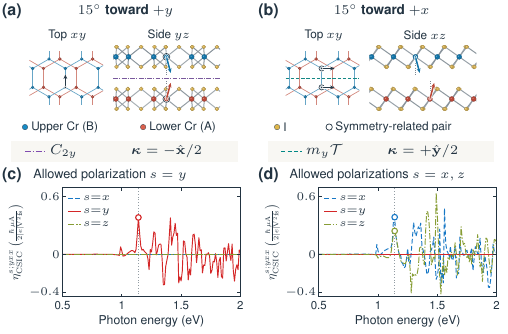}
	\caption{Canting-plane selection of spin polarization for CSIC flowing along $y$ in bilayer \cri{} under $\mathbf E\parallel x$. (a,b) Canting by $15^\circ$ toward $+y$ ($yz$ plane) or $+x$ ($xz$ plane) preserves $C_{2y}$ or $m_y\mathcal T$, respectively. (c,d) Corresponding CSIC showing that only longitudinal spin ($s=y$) is allowed for $yz$ canting (c), whereas only transverse spin ($s=x,z$) is allowed for $xz$ canting (d). Circles mark the symmetry-allowed components at $1.14$~eV.}
	\label{f:sectors}
\end{figure}

\emph{Orientation of vector spin chirality and selection of spin polarization}---To test how the orientation of $\bm\kappa$ relative to the host lattice selects the transported spin polarization, we fix the light polarization along $x$, the spin-current flow along $y$ and the canting angle at $15^\circ$. Rotating the in-plane magnetic field from $+y$ to $+x$ turns the canting plane from $yz$ to $xz$ and rotates $\bm\kappa$ from $-\hat{\mathbf x}$ to $+\hat{\mathbf y}$ at fixed $|\bm\kappa|$ [Fig.~\ref{f:sectors}(a,b)]. Despite the identical optical drive and flow direction, the allowed spin polarization of the CSIC switches completely. The $yz$ canting permits strictly longitudinal spin ($s=y$), whereas $xz$ canting forbids the longitudinal component and allows only transverse spin ($s=x,z$) [Fig.~\ref{f:sectors}(c,d)].

This polarization switch reflects how the residual magnetic point symmetry acts differently on $\PT$-odd and $\PT$-even responses. For $yz$ canting ($\bm\kappa\parallel-\hat{\mathbf x}$), the surviving twofold rotation $C_{2y}$ preserves both the linear drive $|E_x|^2$ and the flow direction $y$. Both CSIC and MSSC can therefore carry only the spin component even under $C_{2y}$, namely longitudinal spin ($s=y$). Rotating to $xz$ canting ($\bm\kappa\parallel+\hat{\mathbf y}$) replaces $C_{2y}$ with the magnetic mirror symmetry $m_y\mathcal T=(\PT)C_{2y}$. Because $|E_x|^2$ and the flow direction remain even under $C_{2y}$, the $\PT$-odd CSIC must now carry a spin component odd under $C_{2y}$, selecting strictly transverse polarizations ($s=x,z$), whereas the $\PT$-even MSSC remains locked to longitudinal spin ($s=y$)~\cite{sm}. A purely geometric requirement that the polarization be perpendicular to $\bm\kappa$ cannot explain this selection, since it would also allow $s=z$ in the $yz$-canted state. Instead, the polarization filter arises from the interplay between the canting plane and the monoclinic crystal symmetry.

This symmetry-enforced filtering establishes two complementary separation strategies within the resonant interband response. For $yz$ canting, CSIC and MSSC coexist in the longitudinal channel, so isolating the chiral injection signal at $1.14$~eV requires taking the half-difference between opposite canting fields. For $xz$ canting, by contrast, spin-polarization projection alone isolates transverse CSIC from longitudinal MSSC, while the cant-odd $s=y$ signal vanishes identically even where transverse injection is finite.

\emph{Discussion and summary}---We propose to identify the N\'eel domain in bilayer \cri{} by gate-dependent zero-field Kerr rotation~\cite{hg} and probe spin accumulation at zero bias using remote ferromagnetic contacts on edge-coupled graphene channels~\cite{tombros,luospin,gurramspin,fgtgraphene}.
After subtracting charge backgrounds~\cite{volmerNL} and calibrating the signed detector gain at each field~\cite{luospin,gurramspin}, we would compare opposite fields within one domain. Among the resonant shift and injection terms of Eq.~(\ref{eq:response}), the linear signal odd in $B_y$ selects CSIC, and the circular signal odd in both $B_y$ and helicity selects CSSC [Fig.~\ref{f:maps}(b)--(e)].
Both signals should reverse between N\'eel domains at fixed $B_y$ with unchanged detector magnetization. Rotating the field from $y$ to $x$ tests the polarization switch [Fig.~\ref{f:sectors}(c,d)].
At the $1.14$~eV longitudinal CSIC peak [Fig.~\ref{f:maps}(d)], we estimate a charge-equivalent spin current of $0.23~\mathrm{nA}$ for $\theta=\pm15^\circ$, $10~\mu\mathrm W$ incident power, and $\tau=0.1~\mathrm{ps}$~\cite{fei}. With the collection efficiency and detector sensitivity assumed in Sec.~III of the Supplemental Material~\cite{sm}, this corresponds to a first-harmonic rms voltage of $2.6~\mathrm{nV}$ per detector.

In summary, spin canting enables magnetic control of time-even bulk spin photocurrents. At fixed N\'eel orientation, light polarization, and flow direction, reversing the relative handedness of the moments reverses the chiral current, while the canting plane relative to the lattice selects its spin polarization.
The symmetry argument applies to two- and three-dimensional antiferromagnets with inversion-related sublattices in centrosymmetric parent lattices, provided canting breaks $\PT$ symmetry of the collinear state and the residual magnetic group permits the response. It also guides the search for zero-field analogues in spin spirals and frustrated magnets whose chirality patterns allow inversion-odd, time-even photocurrent tensors~\cite{cuono26,mostovoy,wu}.
Conversely, these symmetry-selective responses provide an optical probe of chiral domains and noncollinear magnetic order.

\begin{acknowledgments}
We acknowledge support from the National Natural Science Foundation of China (Grant Nos.~12474047, 12574340, and 12574054) and the Quantum Science and Technology-National Science and Technology Major Project (Grant No.~2025ZD0300200). Part of this work was performed using the High Performance Computer of Shanxi University.
\end{acknowledgments}

\emph{Data availability}---The optical response tensors, momentum-resolved injection data, and analysis scripts are available from the corresponding authors upon reasonable request.

\emph{AI Use Disclosure}---The authors used Codex to assist with manuscript preparation and revision, figure preparation, and numerical code consistency checks. All AI-assisted work was directed, reviewed, and verified by the authors, who take full responsibility for the content of this Letter and its Supplemental Material.

\smallskip
\noindent $^{*}$\href{mailto:zhanglei@sxu.edu.cn}{zhanglei@sxu.edu.cn}\\
$^{\dagger}$\href{mailto:chenjun@sxu.edu.cn}{chenjun@sxu.edu.cn}

\nocite{vasp,pbe,dudarev,d3,souza}
\renewcommand{\bibpreamble}{\interlinepenalty=10000\relax}
\setlength{\bibsep}{2pt plus 1pt}
\bibliography{References}

\onecolumngrid
\section*{End Matter}
\section{Spin selection for the two canting planes}
\label{ap:selection}
\twocolumngrid

\begin{table}[!ht]
	\setlength{\abovecaptionskip}{3pt}
	\renewcommand{\arraystretch}{1.14}
	\caption{Symmetry-allowed tensor components $abc$ for in-plane spin transport and optical excitation in bilayer \cri{} with canting in the $yz$ plane. For linear polarization, only the principal-axis excitations ($xx,yy$) are listed. For circular polarization, both index orderings ($xy,yx$) of the helicity-odd response are shown. Zeros denote symmetry-forbidden components.}
	\label{tab:selection}
	\begin{ruledtabular}
		\begin{tabular}{lcccc}
			Channel & Spin $s$ & $0^\circ$ & $0<|\theta|<90^\circ$ & $|\theta|=90^\circ$\\
			& & $2/m'$ & $2$ & $2/m$\\
			\hline
			\multicolumn{5}{l}{Linear polarization}\\
			CSIC & $x,z$ & 0 & $xxx,xyy$ & 0\\
			& $y$ & 0 & $yxx,yyy$ & 0\\
			MSSC & $x,z$ & $xxx,xyy$ & $xxx,xyy$ & 0\\
			& $y$ & $yxx,yyy$ & $yxx,yyy$ & 0\\[3pt]
			\multicolumn{5}{l}{Circular polarization}\\
			CSSC & $x,z$ & 0 & $yxy,yyx$ & 0\\
			& $y$ & 0 & $xxy,xyx$ & 0\\
			MSIC & $x,z$ & $yxy,yyx$ & $yxy,yyx$ & 0\\
			& $y$ & $xxy,xyx$ & $xxy,xyx$ & 0\\
		\end{tabular}
	\end{ruledtabular}
\end{table}

For $yz$ canting, the signs of polar and axial components under $C_{2y}$ are $(\lambda_x,\lambda_y,\lambda_z)=(-1,+1,-1)$. An allowed tensor component has $\lambda_s\lambda_a\lambda_b\lambda_c=+1$. The optical factor $\lambda_b\lambda_c$ is positive for $xx,yy$ and negative for $xy,yx$. We also impose $\PT$ at $\theta=0^\circ$ and inversion at $|\theta|=90^\circ$ (Table~\ref{tab:selection}).

For the $yxx$ geometry of Fig.~\ref{f:sectors}, write $I_s=\eta_{\rm CSIC}^{s;yxx}$ and $S_s=\sigma_{\rm MSSC}^{s;yxx}$. The respective symmetries of the two canted configurations impose
\begin{equation}
	\begin{aligned}
		yz\ (C_{2y})\!:\quad & I_s= \lambda_s I_s,\quad S_s=\lambda_s S_s,\\
		xz\ (m_y\mathcal T)\!:\quad & I_s=-\lambda_s I_s,\quad S_s=\lambda_s S_s.
	\end{aligned}
	\label{eq:selection}
\end{equation}
The additional minus sign for CSIC follows from its odd parity under $\PT$, whereas MSSC is $\PT$ even. These relations specify allowed components, which may still vanish at individual frequencies. The separation concerns the resonant interband terms of Eq.~(\ref{eq:response}). Any further response with identical symmetry would require independent spectral or dynamical discrimination.
\end{document}